\documentclass[pdflatex,iicol,sn-mathphys-num]{sn-jnl}
\usepackage[T1]{fontenc}
\usepackage{lmodern,graphicx,amsmath,amssymb,booktabs,microtype,xurl}
\usepackage{mathtools}
\usepackage{textcomp}
\usepackage[nameinlink]{cleveref}
\crefname{figure}{Fig.}{Figs.}
\crefname{table}{Table}{Tables}
\crefname{section}{Sect.}{Sects.}
\crefname{subsection}{Sect.}{Sects.}
\crefname{appendix}{Appendix}{Appendices}
\DeclareMathOperator{\sech}{sech}
\DeclareMathOperator{\csch}{csch}
\allowdisplaybreaks
\begin{document}

\title{Acceleration degeneracy in the relaxation of an Unruh--DeWitt detector with unknown preparation}

\author[1]{\fnm{Luong Minh} \sur{Doan}}
\author*[2]{\fnm{Tuan Ngoc} \sur{Do}}\email{tuan.dongoc@phenikaa-uni.edu.vn}

\affil[1]{\orgname{B0Labs}, \orgaddress{\city{Ha Noi}, \country{Vietnam}}}
\affil[2]{\orgname{Phenikaa University}, \orgaddress{\city{Ha Noi}, \country{Vietnam}}}

\abstract{A uniformly accelerated detector sees the Minkowski vacuum as a thermal bath and relaxes towards equilibrium, while its state keeps a memory of the preparation. When this preparation is unknown, different accelerations can lead to the same final state. We determine this acceleration degeneracy for a calibrated Unruh--DeWitt detector, prepared in a pure state and weakly coupled to a massless scalar field. In free space the state after one flight admits at most three accelerations, and at most two once the flight exceeds 1.36 decay times of an inertial detector. The degeneracy fades as the detector forgets its preparation. Three equally spaced energy measurements remove it for pure and mixed preparations, and give a confidence interval for the acceleration that remains valid at equilibrium. A reflecting plane changes the relaxation rate at fixed Unruh temperature, and its distance decides whether it protects the preparation or speeds up its loss. The free-space results hold equally for a static detector in a thermal bath, so they can be tested with superconducting emitters.}


\maketitle

\section{Introduction}

An observer with proper acceleration $a$ sees the Minkowski vacuum as thermal at $T_U=a/(2\pi)$ \cite{r1,r3}. A two-level detector carried along relaxes towards that temperature, and on the way its state retains a memory of its preparation. Acceleration acts on this relaxation twice. It speeds up the loss of the initial population, and it raises the excited population that replaces it. A single final state mixes both effects with the preparation. We ask how many accelerations are consistent with that state when the preparation was never recorded, which measurements single out the true one, and how a boundary changes the memory of the preparation.

\begin{figure*}[t]
\centering
\includegraphics{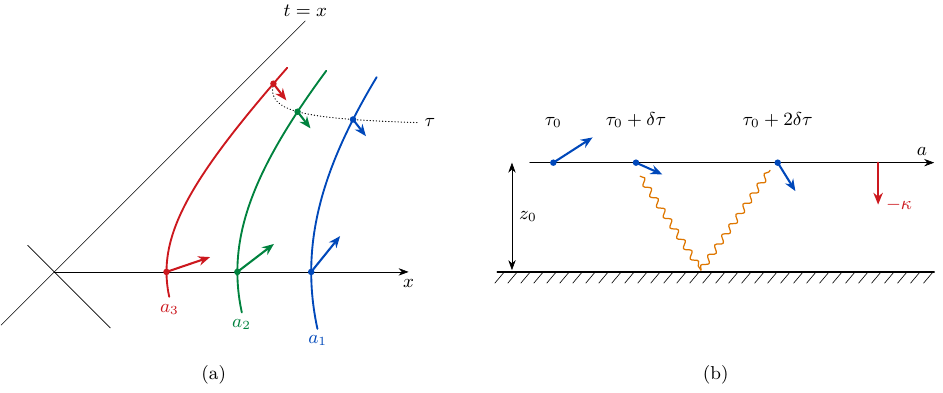}
\caption{(a) Three detectors with accelerations $a_1<a_2<a_3$. Bloch vectors (arrows, excited state up) start differently and coincide at equal proper time $\tau$ (dotted). (b) A detector near a mirror at distance $z_0$ relaxes towards $-\kappa$, at a rate changed by the reflected field (wavy). Its energy is read at three times. Lengths are schematic.}\label{fig:setup}
\end{figure*}

Relativistic quantum metrology quantifies how well acceleration can be read out. Its sensitivity limits are known for field modes and localized detectors \cite{r5,r7} and along several accelerated trajectories \cite{r23}. Recent work treats extended thermometers, the approach to stationarity and detector pairs \cite{Cardi2025,Dickinson2025,r9}, and the joint estimation of the Unruh temperature and an initial-state parameter with two detectors \cite{Bachain2026}. An unknown preparation turns the task into a multiparameter problem, in which the optimal measurements for different parameters compete and the symmetric logarithmic derivative bound understates the attainable cost. The Holevo bound sets the asymptotic collective limit, while the Nagaoka and Gill--Massar bounds describe separable measurements on qubits \cite{r14,r15,r16,r17,r20,r21,r22}. Chang et al. evaluated Holevo and Nagaoka-type bounds for the initial population, phase and acceleration of a detector with and without a boundary \cite{r19}.

These multiparameter bounds are local. They describe small deviations from a known operating point, and they stay finite when several separated accelerations give exactly the same density operator (\cref{fig:setup}a). Such a degeneracy survives any number of copies and any measurement on them. The number of solutions therefore limits acceleration estimation before precision does.

We determine this structure for a calibrated point detector in the weak-coupling Markov regime. At fixed coherence the final inversion follows two height profiles in the acceleration, and their turning points count the solutions. One free-space flight from an unknown pure preparation admits at most three accelerations, and at most two beyond 1.36220 inertial decay times. In an explicit example, accelerations of 4.10, 5.73 and 6.87 in units of the detector gap lead to one density operator after the same proper time. At late times the second solution converges to the true one as the preparation is forgotten.

Three equally spaced energy readings remove the ambiguity for every repeated preparation, pure or mixed (\cref{fig:setup}b). Detailed balance ties the acceleration to the equilibrium population, while the unknown preparation and relaxation rate affect only the transient. The resulting stability bound holds for every preparation and requires only a lower limit on the rate, which in free space is the inertial rate $\Gamma_0$. It yields a finite-count confidence interval for the acceleration that remains valid at equilibrium. With $32\,768$ simulated shots per reading the interval separates the three accelerations of the example.

The relaxation rate also sets how much of the preparation survives. A reflecting plane changes it at fixed thermal polarization and thereby acts as a longer or shorter free flight. Chang et al. reported that a boundary systematically lowers the Holevo and Nagaoka costs \cite{r19}. We find that the distance to the plane sets the sign of the change and give settings at which both the collective and separable costs rise. Two numbers, the absorption and emission odds, tell when one flight preserves the preparation better than another for every task. We also locate the time at which population and phase become collectively compatible.

The free-space results apply equally to a detector at rest in a bath at temperature $T$, with $a$ replaced by $2\pi T$, which connects them to microwave thermometry (\cref{sec:setup}). \Cref{sec:channel} sets up the channel and the estimation bounds, and \cref{sec:inference} develops the count and the energy protocol. \Cref{sec:order,sec:compat,sec:limits} treat the order of flights, the compatibility time and the measurement costs. \Cref{sec:numerics} gives numerical results. Throughout, $\hbar=c=k_B=1$.

\section{The accelerated detector as a thermal channel}\label{sec:channel}

\subsection{Detector, field and worldline}\label{sec:setup}

\textbf{Detector and coupling.} The detector is a point-like two-level system with ground state $|g\rangle$, excited state $|e\rangle$, gap $\omega_0$ and proper time $\tau$. It couples with strength $\mu$ to a massless real scalar field $\Phi$ in $(3+1)$-dimensional Minkowski spacetime. The interaction-picture Hamiltonian with respect to proper time is
\begin{equation}
H_I(\tau)=\mu\,\big(\sigma_+e^{i\omega_0\tau}+\sigma_-e^{-i\omega_0\tau}\big)\,\Phi[\mathsf x(\tau)],\label{eq:1}
\end{equation}
with $\mathsf x(\tau)$ the worldline, $\sigma_+=|e\rangle\langle g|=\sigma_-^\dagger$ and $\boldsymbol\sigma=(\sigma_x,\sigma_y,\sigma_z)$ the Pauli matrices. In this standard Unruh--DeWitt coupling \cite{r1,r3}, field fluctuations flip the two-level probe of \cite{r7,r19,r23} up and down.

\textbf{Field state and worldline.} The field is in the Minkowski vacuum and the detector follows the uniformly accelerated trajectory \cite{r19}
\begin{equation}
\begin{aligned}
t&=a^{-1}\sinh(a\tau),\quad x=a^{-1}\cosh(a\tau), \\
y&=0,\quad z=z_0.
\end{aligned}\label{eq:2}
\end{equation}

\textbf{Reduced dynamics.} We use the weak-coupling limit \cite{r28}. The accelerated-atom generator of \cite{r27} also allows longitudinal noise. For the transverse coupling \eqref{eq:1}, the Born--Markov and secular approximations give the evolution of the detector state $\rho$ in the Schr\"odinger picture to second order in $\mu$ \cite{r19,r23},
\begin{equation}
\begin{aligned}
\frac{d\rho}{d\tau}={}&-\frac{i\Omega}{2}[\sigma_z,\rho] +\gamma_\downarrow\big(\sigma_-\rho\sigma_+-\tfrac12\{\sigma_+\sigma_-,\rho\}\big) \\
&+\gamma_\uparrow\big(\sigma_+\rho\sigma_--\tfrac12\{\sigma_-\sigma_+,\rho\}\big),
\end{aligned}\label{eq:3}
\end{equation}
with $\Omega$ the gap including the Lamb shift. The detector emits into the field at rate $\gamma_\downarrow$ and absorbs from it at rate $\gamma_\uparrow$. An inertial detector in the vacuum only emits. An accelerated one also absorbs, which is its signature of the Unruh effect.

We work at weak coupling and late times, $\Gamma\ll\omega_0$ and $\tau\gg\omega_0^{-1}$, with $\Gamma=\gamma_\downarrow+\gamma_\uparrow$ the total rate. We exclude early memory effects \cite{r31} and finite switching \cite{r32}. The field enters through its Wightman function in the Minkowski vacuum $|0\rangle$, $\mathcal G^+(s)=\langle0|\Phi[\mathsf x(\tau+s)]\Phi[\mathsf x(\tau)]|0\rangle$, which for constant acceleration depends only on the proper-time lag $s$. Its Fourier transform $\mathcal G(\omega)=\int_{-\infty}^\infty e^{i\omega s}\mathcal G^+(s)\,ds$ is the noise spectrum seen by the detector. The symmetric part $\mathcal G_{\mathrm{sym}}(\omega)=\tfrac12[\mathcal G(\omega)+\mathcal G(-\omega)]$ causes relaxation, and $\Delta(\omega)=2\int_0^\infty ds\,\mathrm{Re}\,\mathcal G^+(s)\sin(\omega s)$ shifts the gap.

The Markov and rotating-wave steps have separate validity conditions \cite{r36,r34}. At late times and $\omega=\omega_0$ they read \cite{r36}
\begin{equation}
\begin{aligned}
\mu^2|\partial_\omega\mathcal G_{\mathrm{sym}}|,\ \mu^2|\partial_\omega\Delta| &\ll1\quad\text{(Markov)}, \\
\mu^2\mathcal G_{\mathrm{sym}}/\omega_0,\ \mu^2|\Delta|/\omega_0 &\ll1\quad\text{(rotating wave)}.
\end{aligned}\label{eq:4}
\end{equation}

We keep $\omega_0/a$ arbitrary, whereas \cite{r34} uses the stronger hierarchy $\omega_0\ll a$. The rotating-wave step leaves the populations unchanged \cite{r36}. For \eqref{eq:2}, $\Delta$ diverges logarithmically in the point limit \cite{r36}. A finite detector size removes this divergence.

\textbf{Detector size.} Consider a rigid, spherically symmetric detector of radius $\ell$ in its instantaneous rest frame \cite{r38}. Its density is a uniform ball of radius $0.9\ell$ convolved with a smooth radial bump of radius $0.1\ell$. A point displaced by $\boldsymbol\xi$ from the centre has the redshift factor $1+a\xi_1$, with $\xi_1$ the component along the acceleration. In the proper time of the centre, averaging the field correlation over all pairs of points $\boldsymbol\xi,\boldsymbol\xi'$ multiplies both point rates by
\begin{equation}
\begin{aligned}
g&=\mathbb{E}\!\left[\frac1\Upsilon\,\frac{\chi}{\sinh\chi}\,\frac{\sin(\omega_0\chi/a)}{\omega_0\chi/a}\right], \\
\chi&=2\sinh^{-1}\frac{a|\boldsymbol\xi-\boldsymbol\xi'|}{2\sqrt\Upsilon}, \\
\Upsilon&=(1+a\xi_1)(1+a\xi'_1).
\end{aligned}\label{eq:5}
\end{equation}

Here $\mathbb E$ averages $\boldsymbol\xi$ and $\boldsymbol\xi'$ independently over the density, $a\ell<1$, and $\chi/a$ is the light travel time between the two points. The size replaces $\Gamma$ by $g\Gamma$ at unchanged temperature \cite{Perche2021}. At $a=2\omega_0$, $\omega_0\ell=10^{-3}$ and $\mu=10^{-2}$ the relative change of $\Gamma$ is below $8.1\times10^{-6}$ (\cref{app:size}).

\textbf{Rates.} Emission samples the noise at $+\omega_0$ and absorption at $-\omega_0$, so $\gamma_\downarrow=\mu^2\mathcal G(\omega_0)$ and $\gamma_\uparrow=\mu^2\mathcal G(-\omega_0)$. For a point detector on \eqref{eq:2} in free space \cite{r3,r19,r23},
\begin{equation}
\begin{aligned}
\mathcal G(\omega)=\frac{\omega}{2\pi}\,\frac{1}{1-e^{-2\pi\omega/a}}, 
\ \ \mathcal G(-\omega)=e^{-\omega/T_U}\mathcal G(\omega),
\end{aligned}\label{eq:6}
\end{equation}
where the second relation is the KMS condition, which identifies the noise as thermal at $T_U=a/(2\pi)$. We parametrise the two rates by
\begin{equation}
\begin{aligned}
\Gamma\equiv\gamma_\downarrow+\gamma_\uparrow&=\Gamma_0\coth\frac{\pi\omega_0}{a}, \\
\kappa\equiv\frac{\gamma_\downarrow-\gamma_\uparrow}{\Gamma}&=\tanh\frac{\pi\omega_0}{a}, \quad
\Gamma_0=\frac{\mu^2\omega_0}{2\pi}.
\end{aligned}\label{eq:7}
\end{equation}

The rate $\Gamma$ sets how fast the detector relaxes. We call $\Gamma\tau$, the number of decay times elapsed, its \emph{clock}. The thermal polarization $\kappa$, the excess of ground over excited population at equilibrium, sets where it relaxes to. The difference $\gamma_\downarrow-\gamma_\uparrow=\Gamma_0$ is the inertial spontaneous-emission rate, independent of $a$, because thermal noise drives absorption and stimulated emission equally. Hence $\Gamma\kappa=\Gamma_0$, and a larger acceleration gives at once a faster clock and a less polarized end point. The master-equation coefficients of \cite{r19,r23} are $\Gamma/4$ and $\kappa\Gamma/4$.

\textbf{Probe states.} Following \cite{r19}, the detector is prepared in the pure state
\begin{equation}
|\psi\rangle=\cos\frac\theta2\,|e\rangle+e^{i\phi}\sin\frac\theta2\,|g\rangle,\label{eq:8}
\end{equation}
where the polar angle $\theta$ fixes the initial excited-state population $\cos^2(\theta/2)$, called the initial weight in \cite{r19}, and $\phi$ is the relative phase. Writing $\rho=\tfrac12(\mathbb I+\mathbf r\cdot\boldsymbol\sigma)$ with Bloch vector $\mathbf r$, we obtain from \eqref{eq:3} \cite{r19}
\begin{equation}
\begin{aligned}
\mathbf r(\tau)=\begin{pmatrix}\sqrt p\,\sin\theta\cos(\phi+\Omega\tau)\\ \sqrt p\,\sin\theta\sin(\phi+\Omega\tau)\\ p\cos\theta-\kappa(1-p)\end{pmatrix}, 
\quad p=e^{-\Gamma\tau}.
\end{aligned}\label{eq:9}
\end{equation}

A fraction $p$ of the initial inversion survives the flight, and the thermal value $-\kappa$ fills the rest.

Up to a rotation by $\Omega\tau$ about the $z$ axis, which is independent of $(\theta,\phi)$ and drops out of every bound for these parameters, the flight acts on Bloch vectors as the affine map
\begin{equation}
\begin{aligned}
&\Lambda_{p,\kappa}(\mathbf r)=S\mathbf r+\mathbf c, \\
&S=\mathrm{diag}(\sqrt p,\sqrt p,p), \\
&\mathbf c=(0,0,-\kappa(1-p)).
\end{aligned}\label{eq:10}
\end{equation}

The matrix $S$ shrinks the Bloch ball and $\mathbf c$ displaces it towards the thermal state. Once the axial rotation is removed, only $(p,\kappa)$ depend on the trajectory. The generator \eqref{eq:3} contains no pure dephasing, so the coherence time is $T_2=2T_1$, the longest that the relaxation time $T_1=1/\Gamma$ allows. Equation~\eqref{eq:10} describes a generalized amplitude-damping channel \cite{r40} with damping parameter $1-p$ and equilibrium excited population $(1-\kappa)/2$.

\textbf{Reflecting boundary.} A perfectly reflecting plane at $z=0$ forces the field to vanish there, so the direct field interferes with its reflection. The Wightman function is the free one minus its image \cite{r19,r41}. For the worldline \eqref{eq:2}, parallel to the plane at distance $z_0$, both rates acquire the same factor \cite{r19,r41},
\begin{equation}
\begin{aligned}
&\gamma_{\uparrow,\downarrow}\to(1-f)\gamma_{\uparrow,\downarrow}, \\
&f(a,z_0)=\frac{\sin\!\big[(2\omega_0/a)\sinh^{-1}(a z_0)\big]}{2\omega_0 z_0\sqrt{1+a^2z_0^2}},
\end{aligned}\label{eq:11}
\end{equation}
so that
\begin{equation}
\Gamma\to(1-f)\,\Gamma,\qquad \kappa\to\kappa .\label{eq:12}
\end{equation}

The mirror changes the clock and preserves the temperature. Here $f$ is the image term, and $1-f$ is the rate multiplier denoted by $f$ in \cite{r41}. The image term tends to 1 on the mirror, where both rates vanish, oscillates in sign with $z_0$, and lies in $(-0.22,1]$. The boundary also changes $\Omega$ through the Lamb shift. An extended detector requires separate averages of the direct and image terms.

\textbf{Realization.} At $a=2\omega_0$ and $\mu=10^{-2}$ one decay time gives $a\tau=4\pi/\mu^2\simeq1.3\times10^5$, so the final Lorentz factor $\cosh a\tau$ is beyond any experiment. For a detector at rest in a bath of the same field at temperature $T$ the Wightman function is $-T^2/\{4\sinh^2[\pi T(s-i0)]\}$. This equals the correlation along \eqref{eq:2} at $a=2\pi T$, so every free-space statement for the point detector holds with $a$ replaced by $2\pi T$. A mirror multiplies both static rates by $1-\sin(2\omega_0z_0)/(2\omega_0z_0)$ at every $T$, which rescales $\Gamma_0$. This static factor is independent of $T$, whereas $f(a,z_0)$ in \eqref{eq:11} varies with $a$. The acceleration-dependent reversal near a mirror (\cref{sec:mirror-trend}) is therefore specific to the accelerated detector and absent in the static experiment.

A radiatively limited superconducting emitter in a microwave line provides such a static detector when its next transition frequency lies well above the bath temperature, which requires strong anharmonicity. Its rates have the form \eqref{eq:7} with $\Gamma_0$ the zero-temperature linewidth. Microwave thermometry with a transmon emitter has covered 35 to 210~mK near 5~GHz \cite{Scigliuzzo2020}.

\subsection{Limits on joint estimation}

\textbf{Figure of merit.} We estimate $d$ parameters $\lambda=(\lambda_1,\dots,\lambda_d)$ from $N$ copies of the final state. The estimators are locally unbiased, that is, correct to first order around the true value, with mean-square-error matrix $V$. A positive matrix $W$ weighs the errors, and the cost is $N\,\mathrm{Tr}[WV]$ \cite{r12,r14}. Its lower bounds obey \cite{r19,r22}
\begin{equation}
C_{\mathrm{MI}}\ \ge\ C_{\mathrm{NH}}\ \ge\ C_H\ \ge\ C_S .\label{eq:13}
\end{equation}

Here $C_{\mathrm{MI}}$ is the optimal cost of separable measurements, which use no entanglement between copies. The Nagaoka--Hayashi bound $C_{\mathrm{NH}}$ follows from a semidefinite program \cite{r22}. The Holevo bound $C_H$ is attained asymptotically by collective measurements, which act jointly on many copies \cite{r12,r14,r15}. The bound $C_S$ from the symmetric logarithmic derivatives (SLDs) $L_i$ treats each parameter as if its optimal measurement left the others undisturbed. With $\partial_i=\partial/\partial\lambda_i$, $F$ the SLD quantum Fisher information matrix, $\|\cdot\|_1$ the trace norm and Hermitian $X_i$, the SLD and Holevo bounds are \cite{r12,r14,r21}
\begin{equation}
\begin{aligned}
C_S&=\mathrm{Tr}[WF^{-1}], \\
F_{ij}&=\mathrm{Re}\,\mathrm{Tr}[\rho L_iL_j], \\
\partial_i\rho&=\tfrac12(L_i\rho+\rho L_i).
\end{aligned}\label{eq:14}
\end{equation}
\begin{equation}
\begin{aligned}
&C_H=\min_X\big\{\mathrm{Tr}[W\,\mathrm{Re}\, Z] +\|\sqrt W\,\mathrm{Im}\,Z\,\sqrt W\|_1\big\}, \\
&Z_{ij}=\mathrm{Tr}[\rho X_i X_j],\quad \mathrm{Tr}[\rho X_i]=0, \\
&\mathrm{Tr}[X_i\partial_j\rho]=\delta_{ij}.
\end{aligned}\label{eq:15}
\end{equation}

For a qubit $C_{\mathrm{MI}}$ is attained and equals the Nagaoka bound $C_N$ for $d=2$ \cite{r16} and the Gill--Massar bound $C_{\mathrm{GM}}$ for $d=3$ \cite{r17}. The right-logarithmic-derivative (RLD) bound $C_R=\mathrm{Tr}[W\,\mathrm{Re}\,F_{\mathrm R}^{-1}]+\|\sqrt W\,\mathrm{Im}\,F_{\mathrm R}^{-1}\sqrt W\|_1$, with $F_{\mathrm R}$ the RLD Fisher matrix, also lies below $C_H$ \cite{r12}.

\textbf{Incompatibility.} The mean Uhlmann curvature $D_{ij}=\mathrm{Tr}[\rho[L_i,L_j]]/(2i)$ \cite{r42} measures how strongly the optimal measurements of two parameters conflict,
\begin{equation}
\begin{aligned}
&D_{ij}=\mathrm{Im}\,\mathrm{Tr}[\rho L_iL_j], \\
&\mathcal R=\max\big|\mathrm{eig}\,(iF^{-1}D)\big|\in[0,1].
\end{aligned}\label{eq:16}
\end{equation}

The equality $C_H=C_S$ holds for all $W$ if and only if $D=0$, that is, $\mathcal R=0$ \cite{r44}. The sign and normalization of $D$ follow \cite{r45}, which makes $D$ twice the curvature defined in \cite{r42}, and $C_H\le(1+\mathcal R)\,C_S$ \cite{r42,r45}.

\textbf{Weights.} The identity weight $W=\mathbb I$ in $(\theta,\phi)$ is that of \cite{r19}. The Fisher weight $W=F$ measures errors in units of the SLD limit, which we call Fisher units. The cost $N\,\mathrm{Tr}[FV]$ is independent of parametrisation. We write $C[F]$ for a cost at this weight, so $C_S[F]=d$. Since $F$ changes with the flight, we use one common weight to compare flights.

\subsection{Estimation geometry in the Bloch ball}

A small change of $\lambda_i$ moves the Bloch vector along $\partial_i\mathbf r$. For $r=|\mathbf r|<1$ and $v_i=\mathbf r\cdot\partial_i\mathbf r$, solving \eqref{eq:14} gives $L_i=\partial_i\mathbf r\cdot\boldsymbol\sigma-v_i(\mathbb I-\mathbf r\cdot\boldsymbol\sigma)/(1-r^2)$. Expanding $\mathrm{Tr}[\rho L_iL_j]$ yields
\begin{equation}
F_{ij}=G_{ij}+\frac{v_iv_j}{1-r^2},\qquad
G_{ij}=\partial_i\mathbf r\cdot\partial_j\mathbf r,\label{eq:17}
\end{equation}
\begin{equation}
D_{ij}=\mathbf r\cdot(\partial_i\mathbf r\times\partial_j\mathbf r).\label{eq:18}
\end{equation}

The second term of $F$ is the extra information from radial steps, which change the purity. The curvature $D_{ij}$ is the signed volume spanned by the Bloch vector and the two steps \cite{r20,r45}. Using $\rho^{-1}=2(\mathbb I-\mathbf r\cdot\boldsymbol\sigma)/(1-r^2)$ gives the RLD Fisher matrix
\begin{equation}
(F_{\mathrm R})_{ij}=\mathrm{Tr}[\partial_j\rho\,\partial_i\rho\,\rho^{-1}]=\frac{G_{ij}+iD_{ij}}{1-r^2}.\label{eq:19}
\end{equation}

Two parameters sweep out a surface $\Sigma$ in the Bloch ball. Where the area element $A=|\partial_1\mathbf r\times\partial_2\mathbf r|$ is nonzero, let $\mathbf N$ be the unit normal and define
\begin{equation}
h=|\mathbf r\cdot\mathbf N|,\qquad t_\parallel^2=\frac{r^2-h^2}{1-h^2}.\label{eq:20}
\end{equation}

Here $h$ is the distance from the maximally mixed state, the centre of the ball, to the tangent plane of $\Sigma$, and $r^2-h^2$ is the squared length of the part of $\mathbf r$ that lies in that plane. For $r>0$, $t_\parallel=0$ means that both parameters rotate the Bloch vector and leave its length unchanged to first order. At $h=0$ some combination of the parameters changes its length alone.

\section{Inferring the acceleration when the preparation is unknown}\label{sec:inference}

We first take a point detector in free space with $a>0$, $\tau>0$ and calibrated $\Gamma_0$. Its preparation is pure, with both angles unknown. \Cref{sec:two-times,sec:energy} extend the analysis to mixed preparations and an uncalibrated relaxation clock.

\subsection{The blind time}

A small increase of $a$ carries the final state further along its path and raises the end point. At one duration the sum of the two displacements looks like a change of preparation, and the detector is blind to acceleration.

To find it, let $J=\partial\mathbf r/\partial(\theta,\phi,a)$ for $0<\theta<\pi$ and write $u=\Gamma\tau$ for the clock. In \eqref{eq:9} the contribution of $\partial_a\Omega$ is parallel to the phase column. Using $p_a=p\,u\,\kappa_a/\kappa$, where the subscript $a$ denotes $\partial_a$, gives
\begin{equation}
\begin{aligned}
\det J&=\frac{p^2\sin\theta\,\kappa_a u}{2\kappa}\big[1+\cos^2\theta-2\cos\theta\,\Xi_\kappa(u)\big], \\
\Xi_\kappa(u)&=\kappa\Big(\frac{e^u-1}{u}-1\Big).
\end{aligned}\label{eq:21}
\end{equation}

Since $(e^u-1)/u=\int_0^1 e^{uy}\,dy$, $\Xi_\kappa$ increases strictly from zero to infinity. For $0<\theta<\pi/2$ there is exactly one \emph{blind time} $\tau_b$,
\begin{equation}
\Xi_\kappa(\Gamma\tau_b)=\frac{1+\cos^2\theta}{2\cos\theta},\label{eq:22}
\end{equation}
and none for $\pi/2\le\theta<\pi$. At $\tau_b$ the vector $\partial_a\mathbf r$ lies in the plane of $\partial_\theta\mathbf r$ and $\partial_\phi\mathbf r$. The Fisher matrix $F_{(3)}$ of $(\theta,\phi,a)$ then has rank two. With $F_{(2)}$ the block of the two angles, the information on $a$ that remains when both angles are unknown is $\det F_{(3)}/\det F_{(2)}$. Using $\det F_{(3)}=(\det J)^2/(1-r^2)$, \eqref{eq:51} and $\det J=A\,\mathbf N\cdot\partial_a\mathbf r$ gives
\begin{equation}
F_{a|\theta\phi}=\frac{\det F_{(3)}}{\det F_{(2)}}=\frac{(\mathbf N\cdot\partial_a\mathbf r)^2}{1-h^2}.\label{eq:23}
\end{equation}

\begin{figure*}[t]
\centering
\includegraphics[width=\linewidth]{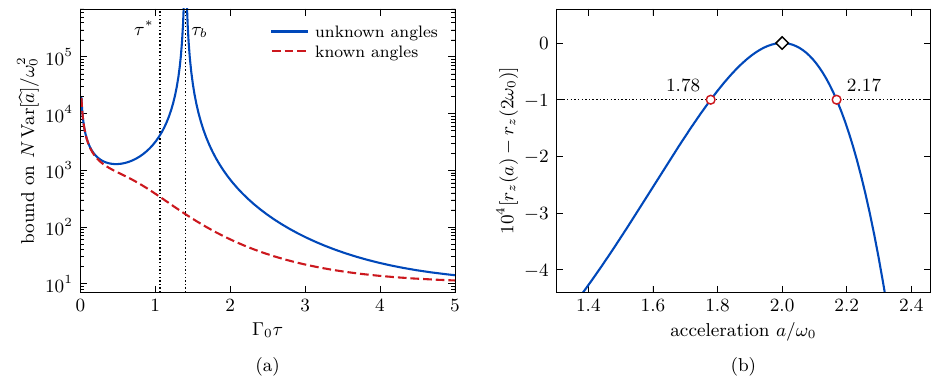}
\caption{(a) Variance bounds for acceleration at $a=2\omega_0$, $\theta=\pi/3$, without the Lamb-shift signal. Vertical lines mark the compatibility time $\tau^*$ and the blind time $\tau_b$. (b) Final inversion at the blind time for fixed transverse radius $R=0.403252$, with its peak at $2\,\omega_0$ (diamond). The accelerations $1.779\,\omega_0$ and $2.169\,\omega_0$ (circles) share one state $10^{-4}$ below the peak.}\label{fig:fig1_acceleration}
\end{figure*}

Where $\det J\ne0$ the reciprocal of \eqref{eq:23} bounds $N\operatorname{Var}[\widehat a]$ from below for estimates $\widehat a$ that are locally unbiased for $a$ and unchanged to first order by either unknown angle \cite{r57}. The simple zero of \eqref{eq:21} makes this bound diverge as $(\tau-\tau_b)^{-2}$ at fixed preparation (\cref{fig:fig1_acceleration}a). At $\tau_b$ no estimator satisfies these conditions. The information $F_{aa}$ at known angles, studied in \cite{r23}, stays positive. The blind time is also the moment at which a second acceleration with the same final state passes through the true one (\cref{sec:count}). It follows the compatibility time $\tau^*$ of \eqref{eq:48}, because $\ln(1+1/y)>2/(1+2y)$ for $y=\kappa\cos\theta$ gives $\Xi_\kappa(\Gamma\tau^*)<1/(2\cos\theta)$.

\subsection{Which spin component to measure}

With $\mathbf N$ held fixed at the operating point, the probabilities $(1\pm\mathbf N\cdot\mathbf r)/2$ respond to acceleration and ignore small changes of the preparation. Their classical Fisher information for $a$ equals \eqref{eq:23}. Normalizing $\partial_\theta\mathbf r\times\partial_\phi\mathbf r$ gives this locally optimal spin axis
\begin{equation}
\begin{aligned}
&N_x+iN_y=\frac{\sqrt p\,\sin\theta\,e^{i\phi_\tau}}{\sqrt{\cos^2\theta+p\sin^2\theta}}, \\
&N_z=\frac{\cos\theta}{\sqrt{\cos^2\theta+p\sin^2\theta}}, \\
&\phi_\tau=\phi+\Omega\tau.
\end{aligned}\label{eq:24}
\end{equation}

\begin{figure}[t]
\centering
\includegraphics{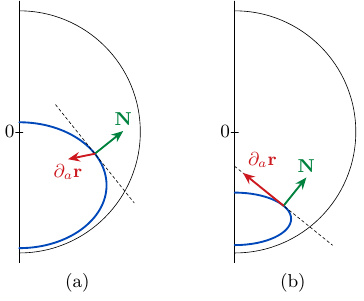}
\caption{Bloch ball (thin) and output surface (thick), the final states of all pure preparations, for $a=2\omega_0$ and $\theta=\pi/3$. (a) At $\Gamma_0\tau=0.6$, $\partial_a\mathbf r$ has a component along $\mathbf N$. (b) At the blind time it lies in the tangent plane (dashed). The vectors $\partial_a\mathbf r$ are enlarged by $8\omega_0$.}\label{fig:normal}
\end{figure}

This axis depends on the unknown angles and on $a$. A first measurement at two durations (\cref{sec:two-times}) therefore identifies the acceleration and the axis, and the remaining detectors measure the spin along $\mathbf N$ adaptively \cite{r57} to reach the precision of \eqref{eq:23}. At the blind time the response of this spin component to acceleration vanishes (\cref{fig:normal}).

\subsection{How many accelerations can one flight hide?}\label{sec:count}

\begin{figure*}[t]
\centering
\includegraphics{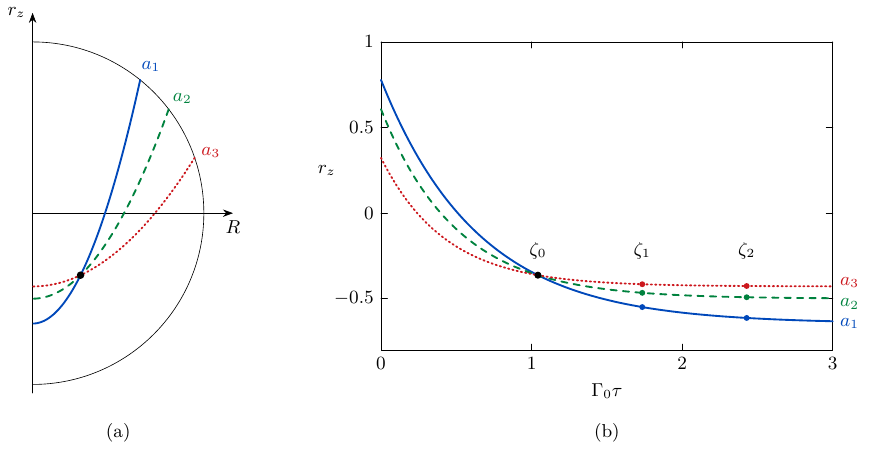}
\caption{(a) Bloch-ball paths for $a_1=4.10\,\omega_0$ (blue, solid), $a_2=5.73\,\omega_0$ (green, dashed) and $a_3=6.87\,\omega_0$ (red, dotted), which meet at $\Gamma_0\tau=1.04187527$ (dot). (b) Inversion of the same detectors. They agree at $\zeta_0$, and the readings $\zeta_1$, $\zeta_2$ at intervals $\delta\tau=\ln2/\Gamma_0$ separate them.}\label{fig:paths}
\end{figure*}

Different preparations can reach one state at the same time under different accelerations (\cref{fig:paths}a). The stronger acceleration erases more of the preparation and ends warmer, and a preparation with more coherence and less inversion compensates for both.

Hold the measured transverse radius $R=(r_x^2+r_y^2)^{1/2}$ fixed. For $R>0$ the azimuth fixes the preparation phase up to the accumulated rotation. Let $b=\Gamma_0\tau$ be the duration in inertial decay times. In free space the clock is $u=b/\kappa$. Coherence decays as $e^{-u/2}$, so the preparation has $\sin\theta=Re^{u/2}$ and $|\cos\theta|=c_\theta\equiv(1-R^2e^u)^{1/2}$. The two signs of the initial inversion give two profiles for the measured height $r_z$ on $b<u\le-2\ln R$,
\begin{equation}
\begin{aligned}
r_z^\pm(u;R)&=\pm e^{-u}c_\theta-b\frac{1-e^{-u}}{u}.
\end{aligned}\label{eq:25}
\end{equation}

The first term is the surviving inversion and the second the contribution of the bath. Each root of $r_z^\pm(u;R)=r_z$ gives a possible acceleration $a=\pi\omega_0/\operatorname{artanh}(b/u)$. The left endpoint $u=b$ is the inertial limit. With increasing acceleration the required initial coherence grows, until the two profiles meet at the equator, $c_\theta=0$.

On the lower profile both contributions to the slope are positive. On the upper profile they compete. At fixed $R$ and $b$,
\begin{equation}
\begin{aligned}
&e^u\,\partial_u r_z^+=bB-Y, \\
&B(u)=\int_0^1(1-y)e^{uy}\,dy=\frac{e^u-1-u}{u^2}, \\
&Y(u;R)=\tfrac12(c_\theta+c_\theta^{-1}).
\end{aligned}\label{eq:26}
\end{equation}

The bath term $bB$ raises the state, because a warmer bath excites the detector more. The preparation term $Y$ lowers it, because a faster clock erases the initial inversion. The profile turns where the two balance.

The logarithmic slope $\beta_B=\partial_u\ln B$ is the mean of $y$ under the density proportional to $(1-y)e^{uy}$. Thus $\beta_B(0)=1/3$ and $0<\partial_u\beta_B=\operatorname{Var}[y]\le1/4$. The slope $\beta_Y=\partial_u\ln Y=\sin^4\theta/[2\cos^2\theta\,(1+\cos^2\theta)]$ obeys $\partial_u\ln\beta_Y=2+\tan^2\theta+\sin^2\theta/(1+\cos^2\theta)>2$. Since $\partial_u\ln\beta_B\le3/4$, the ratio $\beta_Y/\beta_B$ increases strictly. Hence $\partial_u\ln(Y/B)=\beta_Y-\beta_B$ changes sign at most once, from negative to positive. By \eqref{eq:26} the upper profile has at most two turns. Its last segment ends at $c_\theta=0$, where it meets the lower profile from above, so only one of the two contributes at a given height. This gives at most three distinct accelerations.

At $R=0$ the preparations are the two energy eigenstates, with $c_\theta=1$ and $b<u<\infty$. The lower profile remains increasing and the upper slope has the sign of the increasing function $bB-1$, again giving at most three.

\begin{figure}[t]
\centering
\includegraphics[width=\linewidth]{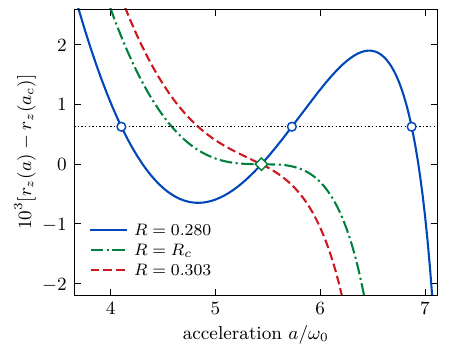}
\caption{Final inversion of the upper profile at $b=1.04187527$, relative to its value at $a_c=5.439\,\omega_0$. At $R=0.280$ three accelerations (circles) share the dotted level. The turning points merge at $R_c=0.297243$ (diamond).}\label{fig:cusp}
\end{figure}

The two turning points merge where $bB=Y$ and $\beta_Y=\beta_B$. There the first two derivatives of the height vanish, with
\begin{equation}
\begin{aligned}
&\partial_u^3 r_z^+=e^{-u}Y(\partial_u\beta_B-\partial_u\beta_Y)<0, \\
&\partial_R\partial_u r_z^+=-e^{-u}\partial_R Y<0,
\end{aligned}\label{eq:27}
\end{equation}
because $\partial_u\beta_Y>2\beta_B\ge2/3$. This is an ordinary cusp \cite{Whitney}. For slightly smaller $R$ three accelerations reach every height between the two turns (\cref{fig:cusp}).

For each $u$ the condition $\beta_Y=\beta_B$ fixes $c_\theta$. The duration $b_c(u)$ at which the two turns merge and the latest such duration $b_*$ follow from
\begin{equation}
\begin{aligned}
&c_\theta^2=\frac{1}{1+\beta_B+\sqrt{\beta_B(\beta_B+4)}}, \\
&b_c(u)=\frac{c_\theta+c_\theta^{-1}}{2B(u)},\qquad b_c(b_*)=b_* .
\end{aligned}\label{eq:28}
\end{equation}

Along $\beta_Y=\beta_B$ we have $d\ln\sin^2\theta/du=\partial_u\beta_B/\partial_u\beta_Y$, with $\partial_u\beta_Y$ taken at fixed $R$. Thus $d\ln b_c/du=\beta_B(\partial_u\beta_B/\partial_u\beta_Y-1)<0$. Since $b_c(0)>0$ and $b_c(u)\to0$ at large $u$, there is one threshold, $b_*\simeq1.36220$. For $0<b<b_*$ the merger lies at $u>b$, hence at finite positive acceleration. For $b\ge b_*$, $bB(b)$ is at least the value of $Y$ at $\beta_Y=\beta_B(b)$. If the upper profile starts downwards at $u=b$, monotonicity of $Y$ and $\beta_Y$ in $\sin^2\theta$ gives $\beta_Y>\beta_B$ there, so $Y/B$ increases thereafter and the profile keeps falling. Otherwise it starts with nonnegative slope and has at most one interior turn. At most two accelerations then remain. After $b_*$ decay times the initial inversion is too weak to produce two turns.

At $R=0$ and $b\ge b_*$, $bB(b)>1$ and both profiles increase toward zero. Since $b_*>\ln 2$, each height in $(2e^{-b}-1,0)$ has one root on each profile. The maximum number of distinct positive accelerations over all final states is therefore
\begin{equation}
\mathcal N_{\max}(b)=\begin{cases}3,&0<b<b_*,\\2,&b\ge b_*.\end{cases}\label{eq:multiplicity}
\end{equation}

The merger at clock $u_c=2$ in \eqref{eq:28} has $b\simeq1.04187527$, $R_c\simeq0.29724302$ and $a_c/\omega_0\simeq5.43880$. At this duration three accelerations give $R=0.28$ and $r_z\simeq-0.36202856$. Their values in units of $\omega_0$ are $4.10147$, $5.72922$ and $6.87235$, with preparation angles $0.67933$, $0.91878$ and $1.24187$ radians. Since the extreme candidates give identical density operators, the triangle inequality bounds the larger root-mean-square error from below by half their separation, about $1.38544\,\omega_0$, for any sample size.

\begin{figure*}[t]
\centering
\includegraphics{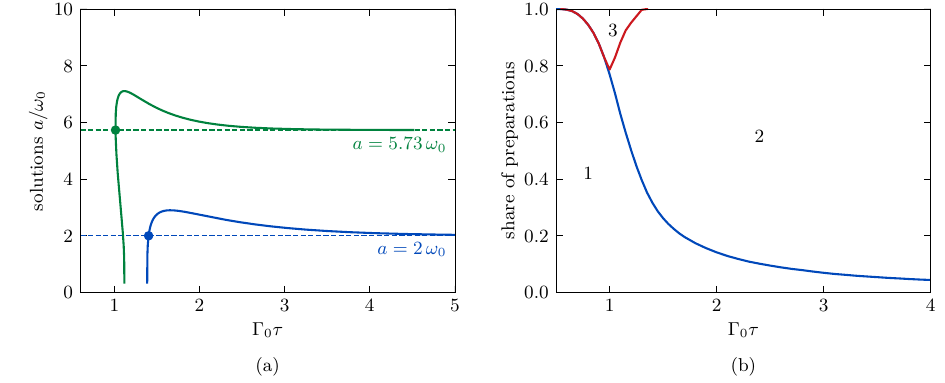}
\caption{(a) True acceleration (dashed) and the other solutions for the same state (solid), for $\theta=\pi/3$ at $a=2\,\omega_0$ and for the middle preparation of \cref{fig:paths}. They cross at the blind time (dots). (b) Cumulative share of preparations with 1, 2 and 3 solutions, from 60\,000 random preparations.}\label{fig:census}
\end{figure*}

\textbf{Frequency and late times.} Draw $a/\omega_0$ uniformly from $[0.5,10]$ and $\cos\theta$ uniformly from $[-1,1]$. Three solutions then occur for about 21\% of the preparations at $b=1$ (\cref{fig:census}b). The share with two solutions grows to about 65\% at $b=1.35$ and 93\% at $b=3$. The late second solution $\tilde a$ has nearly opposite initial inversion. Equating the heights of \eqref{eq:9} for $\pm\cos\theta$ to leading order in $p$ gives its distance
\begin{equation}
|\tilde a-a|\simeq\frac{2p\,|\cos\theta|}{|\kappa_a|},\label{eq:partner}
\end{equation}
so it converges to the true value as the preparation is forgotten (\cref{fig:census}a). For $a=2\omega_0$ and $\theta=\pi/3$ the second solution lies at $2.74$, $2.28$ and $2.03\,\omega_0$ for $b=2,3,5$. The estimate \eqref{eq:partner} gives $0.30\,\omega_0$ at $b=3$ and $0.034\,\omega_0$ at $b=5$, against exact distances of $0.28\,\omega_0$ and $0.034\,\omega_0$.

\textbf{Robustness.} The turning points and their merger survive small smooth corrections to the model \cite{Whitney}. At $R=0.28$ three solutions occur for $r_z$ in an interval of width $2.6\times10^{-3}$, well above the secular-approximation error $1.1\times10^{-4}$ of \cref{app:size}. The count \eqref{eq:multiplicity} assumes pure preparations. For unknown mixed preparations every acceleration with $|S^{-1}(\mathbf r-\mathbf c)|\le1$ reproduces the state, and the discrete solutions widen into intervals.

\textbf{Near a mirror.} The count \eqref{eq:multiplicity} rests on the free-space identity $\Gamma\kappa=\Gamma_0$. Near a mirror $\Gamma\kappa=(1-f)\Gamma_0$, and $f(a,z_0)$ oscillates with $a$, so more than three solutions can occur. At $\omega_0z_0=2.3$ and $\Gamma_0\tau=1$, for example, the accelerations $0.80$, $4.27$, $7.00$ and $11.32\,\omega_0$ share one state, with $\cos\theta=0.98$ at $a=7\,\omega_0$.

\subsection{Two flight durations}\label{sec:two-times}

Coherence has no thermal source, so its decay between two durations reads the clock directly. The change of height then gives the equilibrium. Let identically prepared detectors with $\Gamma>0$ be read out at $0<\tau_1<\tau_2$, and let $r_\perp=r_x+ir_y$. For $r_\perp(\tau_1)\ne0$, the evolution \eqref{eq:3} gives $r_\perp(\tau_2)/r_\perp(\tau_1)=e^{(-\Gamma/2+i\Omega)(\tau_2-\tau_1)}$. The squared modulus of this ratio is the fraction $p_{12}=e^{-\Gamma(\tau_2-\tau_1)}$ of inversion that survives between the readings, and $r_z(\tau_2)=p_{12}\,r_z(\tau_1)-(1-p_{12})\kappa$. Hence
\begin{equation}
\begin{aligned}
\Gamma&=-\frac{\ln p_{12}}{\tau_2-\tau_1},\qquad \kappa=\frac{p_{12}\,r_z(\tau_1)-r_z(\tau_2)}{1-p_{12}}, \\
a&=\frac{\pi\omega_0}{\operatorname{artanh}\kappa}.
\end{aligned}\label{eq:29}
\end{equation}

This identifies the acceleration for pure or mixed preparations with nonzero coherence, even with unknown $\Gamma_0$, mirror response or size factor. The inference uses $T_2=2T_1$. Precision degrades as $p_{12}\to1$ or the coherence is lost.

Pure preparations with zero coherence are the two energy eigenstates. For $0<\kappa<1$ the inversion decreases from the excited state and increases from the ground state, so the drift identifies the initial inversion $r_z(0)=\pm1$. Put $p_1=e^{-\Gamma\tau_1}$ and $k=\tau_2/\tau_1$. The observed ratio $[r_z(\tau_2)-r_z(0)]/[r_z(\tau_1)-r_z(0)]=(1-p_1^k)/(1-p_1)$ increases strictly with $p_1$, since it is the average of the increasing function $k y^{k-1}$ over $p_1\le y\le1$. It therefore fixes the clock and the polarization. For an unrecorded mixed preparation $r_z(0)$ is unknown as well, which calls for a third duration.

\subsection{Energy thermometry for every preparation}\label{sec:energy}

We use three ensembles with the same, possibly mixed, preparation. For $\Gamma>0$ we measure $\sigma_z$ at $\tau_0+j\,\delta\tau$, $j=0,1,2$, and call the spin means $\zeta_j$. Integrating the population equation gives
\begin{equation}
\begin{aligned}
\zeta_j&=-\kappa+(\zeta_0+\kappa)\,p_\delta^{\,j}, \\
p_\delta&=e^{-\Gamma\delta\tau}.
\end{aligned}\label{eq:30}
\end{equation}

Detailed balance ties the end point $-\kappa$ to the acceleration. The amplitude $\zeta_0+\kappa$ holds the unknown preparation, and the survival factor $p_\delta$ of one interval the unknown clock (\cref{fig:setup}b). Each copy is read once, which excludes measurement backaction. The protocol tolerates any common rate factor and any pure dephasing that leaves the populations intact.

Two readings leave $\kappa$ undetermined, because the clock is unknown. In free space with $\Gamma_0$ known exactly, two readings give one equation for $\kappa$. Its solution is unique for $\zeta_0\le0$ or $e^{\Gamma_0\delta\tau}\ge1+2\Gamma_0\delta\tau$. Otherwise two accelerations can remain. The third reading replaces this exact calibration by a lower limit on $\Gamma_0$. Three readings give
\begin{equation}
\kappa=\begin{cases}\dfrac{\zeta_1^2-\zeta_0\zeta_2}{\zeta_0-2\zeta_1+\zeta_2},& \zeta_1\ne \zeta_0,\\[4pt]-\zeta_0,&\zeta_1=\zeta_0.\end{cases}\label{eq:31}
\end{equation}

The first line is Aitken's formula for the limit of an exponential decay, with the sign reversed \cite{Aitken}. Near equilibrium it is a ratio of two small numbers, so for finite data we compare whole traces. Let a second trace of the form \eqref{eq:30} have readings $\zeta'_j$, survival factor $p'_\delta$ and polarization $\kappa'$, and write $\delta_j=\zeta_j-\zeta'_j$. The following combination cancels both decaying terms,
\begin{equation}
\begin{aligned}
&\delta_2-(p_\delta+p'_\delta)\,\delta_1+p_\delta p'_\delta\,\delta_0 \\
&\qquad=(1-p_\delta)(1-p'_\delta)(\kappa'-\kappa).
\end{aligned}\label{eq:32}
\end{equation}

Suppose a lower limit on the rate gives $0<p_\delta,p'_\delta\le Q<1$. In free space $\Gamma\ge\Gamma_0$, so $Q=e^{-\Gamma_0\delta\tau}$. The absolute coefficients in \eqref{eq:32} sum to $(1+p_\delta)(1+p'_\delta)$, which gives a bound independent of the preparation,
\begin{equation}
\begin{aligned}
|\kappa'-\kappa|\le \mathcal E(Q)\max_j|\delta_j|,
\quad \mathcal E(Q)=\left(\frac{1+Q}{1-Q}\right)^2.
\end{aligned}\label{eq:33}
\end{equation}

\begin{figure*}[t]
\centering
\includegraphics{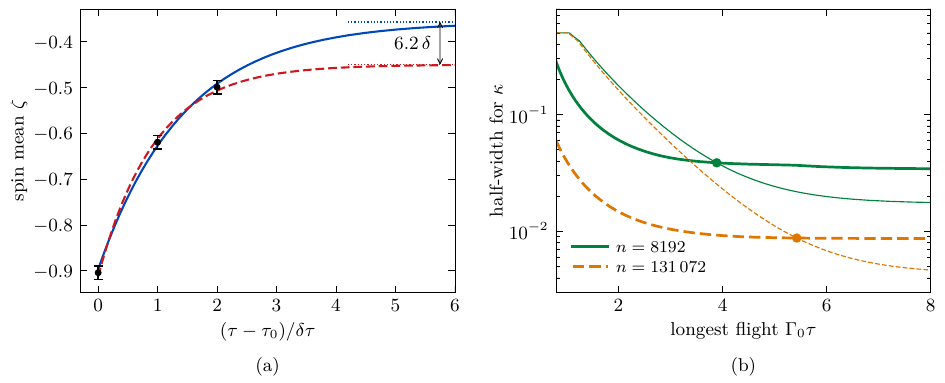}
\caption{(a) Two traces with $p_\delta=0.5$ (solid) and $0.35$ (dashed). Their readings differ by $\delta=0.015$ (bars) and their end points by $6.2\,\delta$. (b) Half-width of the 95\% interval for $\kappa$ from noise-free means of the middle detector of \cref{fig:paths}. Three readings from preparation onwards (thick, $n$ detectors each) and one late reading (thin, $3n$) are equal at the dots.}\label{fig:protocol}
\end{figure*}

The factor $\mathcal E(Q)$ is the largest amplification of a reading error. It equals 9 at $Q=1/2$ and falls with longer spacing. It is the best possible when clock and polarization vary independently. For distinct survival factors near $Q$, suitable amplitudes give $(\delta_0,\delta_1,\delta_2)=\delta(1,-1,1)$, and all terms of \eqref{eq:32} then add (\cref{fig:protocol}a). For small $\delta$ both traces have physical initial populations. The bound \eqref{eq:33} remains finite at equilibrium. From $n$ independent spin outcomes at each duration form the sample means $\widehat \zeta_j$. For $0<\alpha<1$, Hoeffding's inequality and a union bound over six tails give
\begin{equation}
\begin{aligned}
\Pr\!\left[\max_j|\widehat \zeta_j-\zeta_j|\le\epsilon\right]\ge1-\alpha,
\ \ \epsilon=\sqrt{\frac{2\ln(6/\alpha)}{n}}.
\end{aligned}\label{eq:bands}
\end{equation}

Call a trace \eqref{eq:30} physical if $0\le\kappa\le1$ and all $|\zeta_j|\le1$. The physical traces within these bands with $p_\delta\le Q$ define a confidence interval for $\kappa$ through their extreme polarizations. An empty set signals inconsistent data. Two retained traces differ by at most $2\epsilon$ per reading, so the midpoint error is at most $\mathcal E(Q)\epsilon$. Transforming the endpoints in reverse order through \eqref{eq:29} gives an acceleration interval. It is unbounded above if it includes $\kappa=0$ and reaches the inertial limit if it includes $\kappa=1$.

\textbf{Comparison with one late reading.} A detector that has relaxed for long enough gives $-\kappa$ directly. A single reading in free space has bias at most $(1+\kappa)e^{-\Gamma_0\tau}$. At equal total counts $3n$ it gives the narrower interval once the longest flight exceeds about $3.9$ decay times for $n=8192$ and $5.4$ for $n=131\,072$ (\cref{fig:protocol}b). For shorter flights three readings are more precise, because the bias of one reading does not fall with $n$.

\textbf{Comparison with coherent readout.} With coherence, \eqref{eq:29} is an alternative. Take the middle state of \cref{fig:paths} as the first reading and $2\ln2/\Gamma_0$ as the remaining flight. Divide the detectors equally between the settings, with three Pauli axes at each of two durations for tomography, and average over the azimuth. Linear error propagation gives an asymptotic $N\operatorname{Var}[\widehat\kappa]$ of about 5.6 for tomography and 9.1 for energy readings. Energy readings need neither coherence nor a phase reference.

\section{Which flights preserve more information}\label{sec:order}

\subsection{Absorption and emission odds}

Jumps between the two levels erase the memory of the preparation, so what matters is how likely they are compared with survival. We therefore replace $(p,\kappa)$ of \eqref{eq:10} by the \emph{absorption and emission odds}
\begin{equation}
\begin{aligned}
m_\uparrow&=\frac{(1-\kappa)(1-p)}{p}=\frac{2\gamma_\uparrow}{\Gamma}\big(e^{\Gamma\tau}-1\big), \\
m_\downarrow&=\frac{(1+\kappa)(1-p)}{p}=\frac{2\gamma_\downarrow}{\Gamma}\big(e^{\Gamma\tau}-1\big).
\end{aligned}\label{eq:34}
\end{equation}

The transition probabilities are $P_\uparrow=\tfrac12(1-\kappa)(1-p)$ from $|g\rangle$ to $|e\rangle$ and $P_\downarrow=\tfrac12(1+\kappa)(1-p)$ for the reverse. Thus $p=1-P_\uparrow-P_\downarrow$ and $m_{\uparrow,\downarrow}=2P_{\uparrow,\downarrow}/p$, so each of the two odds is a ratio of thermal noise to surviving signal. For $P_\uparrow>0$, detailed balance fixes $m_\downarrow/m_\uparrow=e^{\omega_0/T_U}$.

These two numbers order the flights. Let $\Lambda$ and $\Lambda'$ be two flights with $p,p'>0$. The second can be reached from the first by a further physical operation on the detector, $\Lambda'=M\circ\Lambda$ with $M$ a quantum channel, exactly when both of its odds are at least as large,
\begin{equation}
m'_\uparrow\ge m_\uparrow\quad\text{and}\quad m'_\downarrow\ge m_\downarrow .\label{eq:35}
\end{equation}

A phase experiment tests the same condition (\cref{fig:fig3_odds_plane}). Pair the detector with an isolated reference qubit with states $|0\rangle,|1\rangle$, and prepare
\begin{equation}
\begin{aligned}
|\psi_q(\phi)\rangle&=\sqrt{1-q}\,|e,0\rangle+e^{i\phi}\sqrt q\,|g,1\rangle,
\end{aligned}\label{eq:36}
\end{equation}
with $0<q<1$ the initial ground-state population and the phase imprinted on the detector. The information on $\phi$ after the flight is
\begin{equation}
F_\phi(q)=\frac{8\,q(1-q)}{2+(1-q)\,m_\uparrow+q\,m_\downarrow},\label{eq:37}
\end{equation}
and \eqref{eq:35} holds exactly when $F'_\phi(q)\le F_\phi(q)$ for every $0<q<1$. When \eqref{eq:35} holds, each cost in \eqref{eq:13} is at least as large for the second flight at any common weight $W$. This is true for all parameters written into the state before the flight, with or without the reference.

\subsection{From one flight to another}

Since $\Lambda$ is invertible as a linear map, the only possible operation is $M=\Lambda'\circ\Lambda^{-1}$. Up to a $z$ rotation it multiplies $r_x$ and $r_y$ by $M_\perp$ and sends $r_z$ to $M_zr_z+c_M$, with
\begin{equation}
\begin{aligned}
M_\perp&=\sqrt{p^\prime/p},\qquad M_z=p^\prime/p, \\
c_M&=\frac{p^\prime}{p}\kappa(1-p)-\kappa^\prime(1-p^\prime).
\end{aligned}\label{eq:38}
\end{equation}

The operation is physical if it maps states to states even when the detector is entangled with a reference. For a maximally entangled pair the output has the eigenvalues \cite{r48}
\begin{equation}
\begin{aligned}
&\tfrac14\big[1-M_z\pm c_M\big],
\quad \tfrac14\Big[1+M_z\pm\sqrt{c_M^2+4M_\perp^2}\Big],
\end{aligned}\label{eq:39}
\end{equation}
and all four must be nonnegative. The first pair belongs to the populations, the second to the coherence. Since $M_\perp^2=M_z$, the products of the two pairs coincide. The second pair has a positive sum, so the condition is
\begin{equation}
|c_M|\le1-M_z .\label{eq:41}
\end{equation}

The comparison, in general one of quantum statistical models \cite{r50}, thus reduces to classical transition probabilities. With $m_\downarrow-m_\uparrow=2\kappa(1-p)/p$ and $m_\downarrow+m_\uparrow=2(1-p)/p$ it becomes \eqref{eq:35}. This recovers the composition of successive segments of one trajectory \cite{r48} and solves the composition law of the generalized amplitude-damping channel \cite{r40}. Any measurement after $M$ has an equivalent one before it, also on many copies, so the order carries over to separable and collective costs \cite{r22,r52}.

\begin{figure*}[t]
\centering
\includegraphics[width=\linewidth]{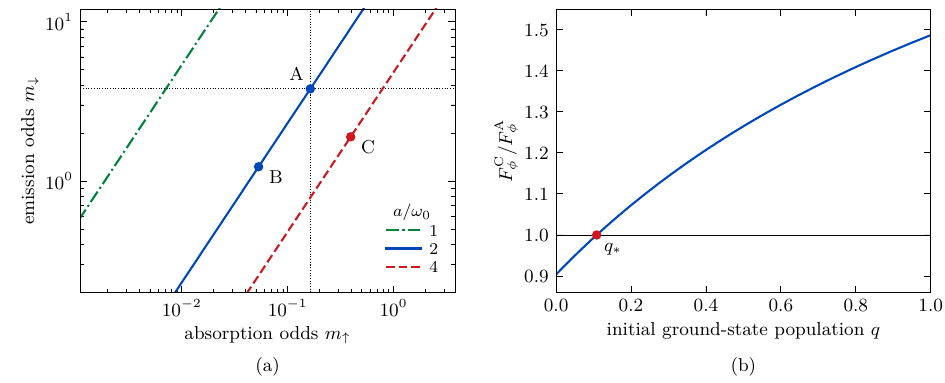}
\caption{(a) Free-space odds as $b$ varies. A has $(a/\omega_0,b)=(2,1)$, B adds a mirror at $\omega_0z_0=0.5$, and C has $(4,0.5)$. Relative to A (dotted lines), flights to the lower left preserve more information and flights to the upper right less. (b) Phase information \eqref{eq:37} of C relative to A, which exceeds one above $q_*\simeq0.10829$.}\label{fig:fig3_odds_plane}
\end{figure*}

After the flight of \eqref{eq:36}, only the block of $|e,0\rangle$ and $|g,1\rangle$ carries the phase. Its trace is $(1-q)(1-P_\downarrow)+q(1-P_\uparrow)$ and its off-diagonal modulus is $\sqrt{pq(1-q)}$. The phase information is $4pq(1-q)$ divided by this trace, which is \eqref{eq:37}. The quantity $8q(1-q)/F_\phi$ is linear in $q$ between the end values $2+m_\uparrow$ and $2+m_\downarrow$. If one of the odds grows and the other falls, the ranking of the flights reverses where $(1-q_*)(m'_\uparrow-m_\uparrow)=q_*(m_\downarrow-m'_\downarrow)$ (\cref{fig:fig3_odds_plane}b).

\subsection{Proper time, mirror and acceleration}\label{sec:mirror-trend}

\textbf{Mirror.} Both odds grow with $\tau$, and so do all costs for parameters written into the state before the flight. By \eqref{eq:12} the mirror preserves $\kappa$. After compensating the known axial rotations,
\begin{equation}
\Lambda^{\mathrm{mirror}}_{\tau}=\Lambda^{\mathrm{free}}_{(1-f)\tau}.\label{eq:42}
\end{equation}

\begin{figure}[t]
\centering
\includegraphics{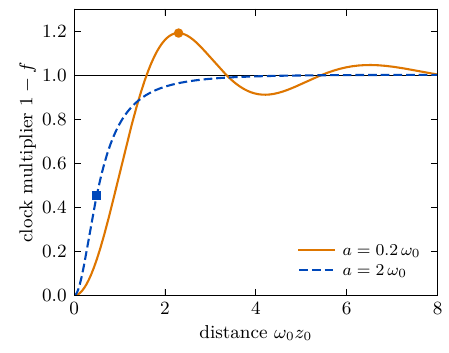}
\caption{Clock multiplier near a mirror. Below one, the preparation lasts longer than in free space. The square and circle mark the settings of \cref{sec:mirror-numbers}.}\label{fig:mirror}
\end{figure}

A mirror is therefore equivalent to a longer or shorter free flight. For $f>0$ the reflected field partly cancels the direct one and protects the preparation, which covers the distance $\omega_0z_0=0.5$ studied in \cite{r19}. For $f<0$ the two add and speed up the loss by less than 22\% (\cref{fig:mirror}). For slow acceleration the first harmful interval is $\pi/2<\omega_0z_0<\pi$.

\textbf{Acceleration.} Compare free flights of equal $\Gamma_0\tau>0$. With $\eta=\pi\omega_0/a$ the clock is $u=\Gamma_0\tau\coth\eta$ and $m_\uparrow=(1-\tanh\eta)(e^u-1)$, in which both factors decrease with $\eta$. For the emission odds the lower polarization and the faster clock oppose each other, and the faster relaxation dominates,
\begin{equation}
\begin{aligned}
\frac{\partial\ln m_\downarrow}{\partial\eta}&=\frac{2}{\sinh2\eta}\left[e^{-\eta}\sinh\eta-\frac{u e^u}{e^u-1}\right]<0,
\end{aligned}\label{eq:43}
\end{equation}
because $e^{-\eta}\sinh\eta<\tfrac12$ while $ue^u/(e^u-1)>1$. In free space the cost of estimating the preparation of a point detector thus never decreases with acceleration. Near a mirror $f$ depends on $a$ and reverses the trend at some distances. At $\omega_0z_0=\pi/2$ and $\Gamma_0\tau=1$ the single-detector phase information is 6.6\% larger at $a=0.5\,\omega_0$ than at $a=0$.

\textbf{Mirror and Unruh absorption.} An inertial detector has $m_\uparrow=0$, while a relaxing accelerated one has $m_\uparrow>0$. By \eqref{eq:35} no further operation turns the latter into the former, with or without a mirror. Near a mirror the accelerated phase information $F_{\phi\phi}=p\sin^2\theta$ nevertheless exceeds the inertial free-space value at equal duration when
\begin{equation}
f(a,z_0)>1-\tanh\frac{\pi\omega_0}{a}.\label{eq:44}
\end{equation}

The absorption odds then increase while the sum of the odds decreases, so each flight is preferable for some probe in \eqref{eq:36}.

\section{When population and phase become compatible}\label{sec:compat}

For a pure state the best measurements of the initial population and phase conflict. Relaxation can remove this conflict completely at one instant. Let a qubit channel $\mathbf r\mapsto S\mathbf r+\mathbf c$ with $\det S\neq0$ act on pure states with initial Bloch vector $\mathbf r_0$, $|\mathbf r_0|=1$. Any two vectors obey $(S\mathbf e_1)\times(S\mathbf e_2)=\det S\,(S^{-1})^{\mathsf T}(\mathbf e_1\times\mathbf e_2)$. With $\mathbf r_0$ given by the angles $(\theta,\phi)$, \eqref{eq:18} becomes
\begin{equation}
D_{\theta\phi}=\det S\,\big(1+\mathbf r_0\cdot S^{-1}\mathbf c\big)\sin\theta .\label{eq:45}
\end{equation}

It vanishes on the circle of preparations with $\mathbf r_0\cdot S^{-1}\mathbf c=-1$. Such a circle exists once the channel has moved the whole Bloch ball so far that its image no longer encloses the maximally mixed state. For the detector, \eqref{eq:10} gives
\begin{equation}
D_{\theta\phi}=p\,\sin\theta\,\big[p-\kappa(1-p)\cos\theta\big],\label{eq:47}
\end{equation}
in agreement with Chang et al. \cite{r19}. The first term comes from the shrinking of the Bloch ball and the second from its displacement towards equilibrium. Their cancellation closes the gap between $C_H$ and $C_S$ at the \emph{compatibility time}
\begin{equation}
\begin{aligned}
\kappa\big(e^{\Gamma\tau^*}-1\big)=\sec\theta
\Longleftrightarrow\quad \tfrac12(m_\downarrow-m_\uparrow)=\sec\theta,
\end{aligned}\label{eq:48}
\end{equation}
or, for a point detector with $\kappa=\tanh(\pi\omega_0/a)$ and image factor $f$ ($f=0$ in free space),
\begin{equation}
\begin{aligned}
\Gamma_0(1-f)\tau^*&=\kappa\ln\!\left[1+\frac{1}{\kappa\cos\theta}\right].
\end{aligned}\label{eq:49}
\end{equation}

\begin{figure}[t]
\centering
\includegraphics{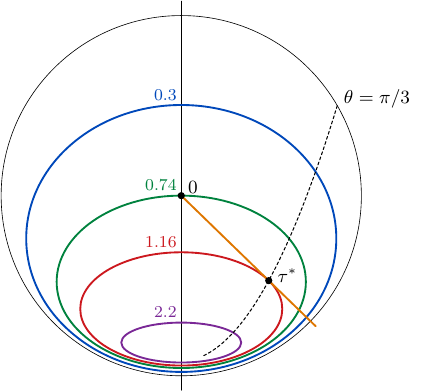}
\caption{Bloch ball and output surface for $a=2\omega_0$ at the marked values of $\Gamma\tau$. The surface first touches the centre $0$ at $\Gamma\tau\simeq0.74$. At $\tau^*$ the line from the centre to the probe $\theta=\pi/3$ (dashed path) is tangent to the surface.}\label{fig:silhouette}
\end{figure}

Such a time exists exactly for $0<\theta<\pi/2$. At $\tau^*$ one has $\mathbf r\cdot\mathbf N=0$, so the tangent plane of the output surface contains the centre of the Bloch ball (\cref{fig:silhouette}). Shrinking alone would keep the centre inside this surface. Relaxation towards a polarized state carries the surface past it. A small change of the initial population then alters only the length of the Bloch vector and a small change of phase only its direction. This compatibility is collective and asymptotic (\cref{sec:limits}).

The circle of compatible preparations first appears at the excited state, at the time $\tau_c$ when an initially excited detector loses its population inversion,
\begin{equation}
e^{\Gamma\tau_c}=1+\frac1\kappa ,\label{eq:50}
\end{equation}
which for an inertial detector in free space is its half-life, $\Gamma_0\tau_c=\ln2$. It then moves towards the equator and stays within $\theta<\pi/2$ at all finite times.

\section{Collective and separable limits}\label{sec:limits}

\subsection{Population and phase}

In Fisher units the extra cost of incompatibility depends only on the two lengths $h$ and $t_\parallel$ of \eqref{eq:20}. For a two-parameter qubit model with $A>0$ and $r<1$,
\begin{equation}
\begin{aligned}
\det F&=A^2\frac{1-h^2}{1-r^2}, \\
|D_{12}|&=Ah,\qquad\mathcal R=h\sqrt{1-t_\parallel^2},
\end{aligned}\label{eq:51}
\end{equation}
and for any weight, with $e_W=\sqrt{\det W/\det F}$,
\begin{equation}
\begin{aligned}
C_N&=C_S+2e_W, \\
C_Z&=C_S+2\mathcal R\,e_W, \\
C_R&=(1-t_\parallel^2)\,\mathrm{Tr}[WG^{-1}]+2\mathcal R\,e_W,
\end{aligned}\label{eq:52}
\end{equation}
\begin{equation}
\begin{aligned}
\bar C&=\tfrac12(C_Z+C_S), \\
C_H&=\begin{cases} C_R,& C_R\ge \bar C,\\[2pt] C_R+\dfrac{(\bar C-C_R)^2}{C_Z-C_R},& C_R<\bar C.\end{cases}
\end{aligned}\label{eq:53}
\end{equation}

At the Fisher weight $W=F$ these reduce to $C_S=2$, $C_N=4$ and
\begin{equation}
C_H[F]=\begin{cases}2+2\mathcal R-t_\parallel^2, & \mathcal R\ge t_\parallel^2,\\[2pt] 2+\mathcal R^2/t_\parallel^2, & \mathcal R<t_\parallel^2.\end{cases}\label{eq:54}
\end{equation}

Here $C_Z\equiv C_S+\|\sqrt W F^{-1}DF^{-1}\sqrt W\|_1$ is the Holevo functional \eqref{eq:15} evaluated at $X_i=\sum_j(F^{-1})_{ij}L_j$. Equation~\eqref{eq:53} is Suzuki's formula \cite{r20} and $C_N$ is Nagaoka's bound \cite{r16}. Separable measurements thus always cost twice the SLD bound in Fisher units, while collective measurements cost between one and two times this bound.

The determinant in \eqref{eq:51} follows from \eqref{eq:17} and $\sum_{ij}v_i(G^{-1})_{ij}v_j=r^2-h^2$. The two-dimensional identity $F^{-1}DF^{-1}=D/\det F$ gives $C_Z$. Inverting \eqref{eq:19} using $\det G-D_{12}^2=A^2(1-h^2)$ yields $C_R$ in \eqref{eq:52}. At $W=F$, $e_W=1$, $C_R=2-t_\parallel^2+2\mathcal R$ and $C_Z=2+2\mathcal R$. The condition $C_R\ge\bar C$ in \eqref{eq:53} is then $\mathcal R\ge t_\parallel^2$. At $t_\parallel=\mathcal R=0$ the first expression applies.

For the accelerated detector \eqref{eq:9},
\begin{equation}
\begin{aligned}
h&=\frac{|\,p-\kappa(1-p)\cos\theta\,|}{\sqrt{\cos^2\theta+p\sin^2\theta}}, \\
r^2&=p\sin^2\theta+\big[p\cos\theta-\kappa(1-p)\big]^2 .
\end{aligned}\label{eq:56}
\end{equation}

Define the gain of collective over separable measurements as $\mathcal A=C_N[F]/C_H[F]$. For $\tau\to0$ and $0<\theta<\pi$ the state is pure, $\mathcal R\to1$, $t_\parallel\to0$ and $\mathcal A\to1$. At $\tau^*$, $h=0$ and $\mathcal A=2$, the largest value a qubit allows. At late times and finite acceleration, $0<\kappa<1$, coherence outlives inversion. The output surface, an ellipsoid with semi-axes $(\sqrt p,\sqrt p,p)$, flattens into a disc perpendicular to the thermal Bloch vector $-\kappa\hat{\mathbf z}$. For $\cos\theta\neq0$ one has $h\to\kappa$, $t_\parallel\to0$, $\mathcal R\to\kappa$ and
\begin{equation}
\begin{aligned}
\mathcal A\longrightarrow\frac{2}{1+\kappa} 
=1+e^{-2\pi\omega_0/a}=1+e^{-\omega_0/T_U}.
\end{aligned}\label{eq:57}
\end{equation}

The late-time gain is one plus the Boltzmann factor at the Unruh temperature, so collective measurements help more in a hotter bath. Both costs diverge at any fixed weight. For $\theta=\pi/2$ one finds $\mathcal A\to2$. For an inertial detector, $\kappa=1$, the output approaches a pure state with $\mathcal R\to|\cos\theta|$ and $t_\parallel^2\to\sin^2\theta$, giving $\mathcal A\to12/7$ at $\theta=\pi/3$.

For the identity weight used in \cite{r19} the same formulas apply with $G=\mathrm{diag}\big(p(\cos^2\theta+p\sin^2\theta),\,p\sin^2\theta\big)$ and
\begin{equation}
\begin{aligned}
F_{\phi\phi}&=p\sin^2\theta,\qquad F_{\theta\phi}=0, \\
F_{\theta\theta}&=p(\cos^2\theta+p\sin^2\theta) \\
&\quad+\frac{p^2(1-p)^2\sin^2\theta\,(\cos\theta+\kappa)^2}{1-r^2},
\end{aligned}\label{eq:58}
\end{equation}
so that $C_S=F_{\theta\theta}^{-1}+F_{\phi\phi}^{-1}$ and $C_N=(F_{\theta\theta}^{-1/2}+F_{\phi\phi}^{-1/2})^2$.

Chang et al. attain the Nagaoka bound with a four-outcome measurement \cite{r19}. For a diagonal weight, measuring the two normalized SLD spin axes with probabilities proportional to $(W_{ii}/F_{ii})^{1/2}$ also attains it.

\subsection{Population, phase and acceleration}

Where $\det J\ne0$, small changes of $(\theta,\phi,a)$ move the Bloch vector in every direction, and estimating them is equivalent to determining the whole state. The Holevo bound then equals the RLD bound \cite{r12,r20}, and the separable cost follows from Gill and Massar \cite{r17}. If the three components of $\mathbf r$ are taken as parameters, the inverse Fisher matrix is $K=\mathbb I-\mathbf r\mathbf r^{\mathsf T}$ and $D_{ij}=\epsilon_{ijk}r_k$. Transforming to $\lambda=(\theta,\phi,a)$ with the Jacobian $J$ of \eqref{eq:21} turns the weight into $W_{\mathbf r}=(J^{-1})^{\mathsf T}WJ^{-1}$ and gives
\begin{equation}
\begin{aligned}
C_H&=C_R=\mathrm{Tr}[W_{\mathbf r} K] +2\sqrt{\mathbf r^{\mathsf T}\mathrm{adj}(W_{\mathbf r})\,\mathbf r}, \\
C_{\mathrm{GM}}&=\Big(\mathrm{Tr}\!\Big[\sqrt{W_{\mathbf r}^{1/2}KW_{\mathbf r}^{1/2}}\,\Big]\Big)^2,
\end{aligned}\label{eq:60}
\end{equation}
with $\mathrm{adj}$ the adjugate matrix.

In free space, differentiating \eqref{eq:9} gives
\begin{equation}
\begin{aligned}
\partial_a\mathbf r
&=\kappa_a(p-1)\hat{\mathbf z}+\tau\,\partial_a\Omega\,\partial_\phi\mathbf r\\
&\quad+p_a\left(\frac{r_x}{2p},\frac{r_y}{2p},\cos\theta+\kappa\right),\\
\kappa_a&=-\frac{\pi\omega_0}{a^2}\sech^2\!\left(\frac{\pi\omega_0}{a}\right),\\
p_a&=-\Gamma_0\tau\,p\,\frac{\pi\omega_0}{a^2}\csch^2\!\left(\frac{\pi\omega_0}{a}\right).
\end{aligned}\label{eq:acceleration-column}
\end{equation}

The first term is the warming of the end point, the second the rotation caused by the Lamb shift, and the third the faster clock. The rotation leaves $\det J$ and \eqref{eq:23} unchanged and enters the costs at weights other than $F$. Equation~\eqref{eq:60} explains the numerical equality of the Holevo and RLD bounds in \cite{r19}. Their acceleration coordinate is $\omega_0/a$, so comparing costs requires transforming the weight. With $W=F$ the Jacobian cancels, giving the full-qubit tomography costs \cite{r14,r17,r45},
\begin{equation}
\begin{aligned}
C_S[F]&=3,\qquad C_{\mathrm{GM}}[F]=9, \\
C_H[F]&=3+2r.
\end{aligned}\label{eq:61}
\end{equation}

The collective cost depends on the flight only through the purity, and the gain $9/(3+2r)$ is largest when the detector is most mixed. Equation~\eqref{eq:60} fails at the blind time \eqref{eq:22}, where $\det J=0$.

\section{Numerical results}\label{sec:numerics}

\begin{table*}[t]
\centering
\caption{Free-space flight at $a=2\omega_0$, $\theta=\pi/3$. The costs $C_S,C_H,C_N$ use the identity weight, and $\mathcal A=C_N[F]/C_H[F]$. The third row is the compatibility time.}\label{tab:result1}
\small
\begin{tabular}{@{}rrrrrrrr@{}}
\toprule
$b$ & $p$ & $\mathcal R$ & $C_S$ & $C_H$ & $C_N$ & $C_H[F]$ & $\mathcal A$ \\ \midrule
0.200 & 0.8041 & 0.7190 & 2.918 & 4.772 & 5.810 & 3.302 & 1.211 \\
0.600 & 0.5199 & 0.3071 & 4.584 & 5.165 & 9.136 & 2.287 & 1.749 \\
1.061 & 0.3144 & 0 & 7.788 & 7.788 & 15.55 & 2.000 & 2.000 \\
1.600 & 0.1747 & 0.2268 & 14.72 & 15.41 & 29.43 & 2.097 & 1.907 \\
3.000 & 0.03797 & 0.5632 & 86.51 & 118.3 & 171.5 & 2.670 & 1.498 \\
\bottomrule
\end{tabular}
\end{table*}

\begin{table*}[t]
\centering
\caption{Three-reading thermometry of the detectors in \cref{fig:paths}, from 3000 runs with $n$ shots per reading. Bias (standard error below $5\times10^{-4}$) and root-mean-square error (RMSE) refer to $\kappa$. The interval is the median 95\% interval for $a/\omega_0$, and the last column is the share of runs that exclude both other accelerations.}\label{tab:result2}
\small
\begin{tabular}{@{}rrrrcr@{}}
\toprule
$a/\omega_0$ & $n$ & Bias & RMSE & Interval & Others excluded \\ \midrule
4.10 & 8192 & 0.0037 & 0.0259 & $[3.21,4.77]$ & 100\% \\
5.73 & 8192 & 0.0047 & 0.0208 & $[4.63,6.37]$ & 99.9\% \\
6.87 & 8192 & 0.0047 & 0.0158 & $[5.68,7.62]$ & 39.6\% \\
4.10 & 32768 & 0.0014 & 0.0127 & $[3.44,4.54]$ & 100\% \\
5.73 & 32768 & 0.0017 & 0.0108 & $[4.94,6.10]$ & 100\% \\
6.87 & 32768 & 0.0024 & 0.0095 & $[6.08,7.25]$ & 99.97\% \\
\bottomrule
\end{tabular}
\end{table*}

\subsection{Detector settings and observables}

We evaluate the map \eqref{eq:10}, with the rates \eqref{eq:11} when a mirror is present. We set $\partial_a\Omega=0$ in \eqref{eq:acceleration-column}, excluding the Lamb-shift signal. Baseline parameters are
\begin{equation}
\omega_0=1,\quad a/\omega_0=2,\quad \theta=\pi/3,\quad \phi=0 .\label{eq:baseline}
\end{equation}

At the durations of \cref{tab:result1} the closed forms for $C_H$ and $C_N$ agree with direct minimization of \eqref{eq:15} and with a semidefinite program to relative accuracy $10^{-9}$. Exponentiating the generator \eqref{eq:3} numerically reproduces the states \eqref{eq:9} to better than $10^{-12}$.

At the settings in \eqref{eq:baseline}, the compatibility time is $b=1.061$, followed by the blind time at $b=1.402$. At $b=0.6$ the bounds on $N\operatorname{Var}[\widehat a]/\omega_0^2$ are 1351 for unknown angles and 790 for known angles. At $b=3$ they fall to 67 and 22 (\cref{fig:fig1_acceleration}a). The blind time moves to $b=1.227$ at $\theta=\pi/6$ and disappears at $\theta=2\pi/3$. For $(\theta,\phi,a/\omega_0)$ at $b=0.6$, the identity-weight costs are $C_S=1357.4$, $C_H=C_R=1425.0$ and $C_{\mathrm{GM}}=1584.3$. In Fisher units the collective and separable costs are 4.300 and 9.

\textbf{Lamb shift.} The omitted phase $\tau\partial_a\Omega$ carries information on $a$ if the angles are known. Let $\Delta_a$ be the shift $\Delta(\omega_0)$ of \cref{sec:setup} at acceleration $a$. In the point limit
\begin{equation}
\begin{aligned}
&\Delta_a-\Delta_{a=0} =\frac{\omega_0}{2\pi^2}\left[\mathrm{Re}\,\psi^{(0)}\!\left(\frac{i\omega_0}{a}\right)-\ln\frac{\omega_0}{a}\right],
\end{aligned}\label{eq:lamb}
\end{equation}
with $\psi^{(0)}$ the digamma function, so $\partial_a\Delta_a\simeq0.0149$ at $a=2\omega_0$. With $\Omega=\omega_0+\mu^2\Delta_a$ this lowers the known-angle bound from 790 to 401 at $b=0.6$ and from 22 to 21 at $b=3$. The unknown-angle bound is the same with and without this phase. Unknown angles thus cost a factor of 3.4 at $b=0.6$.

\subsection{Preparation information in free space and near a mirror}\label{sec:mirror-numbers}

At early times the output is nearly pure and collective measurements gain little (\cref{tab:result1}). At compatibility the Holevo and SLD costs coincide while the separable cost is almost twice as large.

At $b=1$ the free-space odds $(m_\uparrow,m_\downarrow)$ for $a/\omega_0=1,2,4$ are $(0.0064,3.45)$, $(0.164,3.79)$ and $(1.24,5.95)$. Shortening the last flight to $b=0.5$ gives $(0.394,1.89)$ and reverses the emission order. The phase information curves for this flight and the middle one cross at $q\simeq0.108$ (\cref{fig:fig3_odds_plane}).

Near a mirror at $a=2\omega_0$, $b=1$ and $\omega_0 z_0=0.5$ one has $f=0.546$, and the collective and separable identity-weight costs fall from 7.262 and 14.476 to 4.986 and 7.742. At $a=0.2\omega_0$ and $\omega_0 z_0=2.3$ the image term is negative, $f=-0.191$, and the two costs rise from 6.358 and 12.620 to 7.688 and 15.273.

\subsection{Finite-count energy thermometry}

We test the protocol on the three detectors of \cref{fig:paths}. Their states coincide at $b=1.04187527$, so no measurement at that time distinguishes them. We take this flight as the first reading and add two more after $\delta\tau=\ln2/\Gamma_0$ and $2\delta\tau$. Since $\Gamma\ge\Gamma_0$, this fixes $Q=1/2$ from the lower limit alone. At each duration we draw a binomial count with $n$ trials and excited-state probability $(1+\zeta_j)/2$.

Let $[\zeta_j^-,\zeta_j^+]$ be the bands from \eqref{eq:bands} intersected with $[-1,1]$ at $\alpha=0.05$. A trace with survival factor $p_\delta\le Q$ passes through all three bands when, for each $i<j$,
\begin{equation}
\begin{aligned}
\frac{p_\delta^{\,j-i}\zeta_i^--\zeta_j^+}{1-p_\delta^{\,j-i}}\le\kappa&\le\frac{p_\delta^{\,j-i}\zeta_i^+-\zeta_j^-}{1-p_\delta^{\,j-i}}, \\
0\le\kappa&\le1.
\end{aligned}\label{eq:65}
\end{equation}

The extreme values of $\kappa$ over $0\le p_\delta\le Q$ give the interval. As a point estimate we take the physical trace with $p_\delta\le Q$ closest to the data in least squares.

With $n=32\,768$ the interval singles out the true acceleration in at least 2999 of 3000 runs (\cref{tab:result2}). With $n=8192$ the interval for the largest acceleration also contains the middle one in most runs, because their end points, $\kappa=0.428$ and $0.499$, lie closest. No interval reaches the inertial limit $a=0$. Every interval contains the true value, which places the miss probability below $0.001$ at 95\% confidence, so the Hoeffding bands are conservative. The RMSE lies within 14\% of linear error propagation through \eqref{eq:31}.

For the static emitter of \cref{sec:setup} at 5~GHz, the three accelerations are bath temperatures of 157, 219 and 262~mK. The median intervals at $n=32\,768$ become 131--173, 189--233 and 232--277~mK. With the linewidth $\Gamma_0/2\pi=38$~MHz of \cite{Scigliuzzo2020} the longest flight, $2.43/\Gamma_0$, lasts about 10~ns, and weaker coupling lengthens it in proportion.

\section{Conclusions}

A single free-space flight of an Unruh--DeWitt detector with unknown pure preparation leaves up to three accelerations compatible with exact tomography. Stronger acceleration means faster relaxation to a warmer equilibrium, and a different preparation compensates for both. The identity $\Gamma\kappa=\Gamma_0$ controls this count, and the ambiguity lasts as long as the memory of the preparation.

Three energy readings isolate the equilibrium population and thereby the acceleration. They suit flights shorter than the crossover in \cref{fig:protocol}b, beyond which one late reading is more precise. The distance to a mirror decides whether the preparation is estimated better than in free space.

These results describe the stationary regime, after switching and memory effects have decayed \cite{r31,r32,r34,r36}. A two-level emitter in a thermal microwave line offers a direct test. Three bath temperatures bring three preparations to one state, and two later readings separate them (\cref{tab:result2}). In other stationary environments the readings give the local detailed-balance temperature \cite{Perche2021}. A complete count near a mirror, where more than three solutions can occur, is the next step.

\section*{Statements and declarations}

\noindent \textbf{Funding.} The authors received no funding for this work.

\noindent \textbf{Competing interests.} The authors declare no competing interests.

\noindent \textbf{Data availability.} This manuscript has no associated data. The finite-count results use synthetic spin measurements drawn from the equations and parameters given here.

\noindent \textbf{AI Usage.} The authors used ChatGPT (OpenAI) and Claude (Anthropic) to polish and edit the text and to write code for the figures, the numerical results and the numerical checks of the derivations. The authors reviewed all output of these tools and take full responsibility for the content of the article.

\begin{appendices}
\section{Detector size and timescales}\label[appendix]{app:size}
\renewcommand*{\theHequation}{appendix.\thesection.\arabic{equation}}

\textbf{Rate factor.} To derive \eqref{eq:5}, let $\ell_\xi=|\boldsymbol\xi-\boldsymbol\xi'|\le2\ell$ be the separation of two points of the detector. Their Wightman function is $-1/(4\pi^2)$ divided by $(2\Upsilon/a^2)[\cosh(a(s-i0))-\cosh\chi]$. For positive frequency the poles at $as=\pm\chi+i(2\pi j+0)$, $j=0,1,\dots$, give opposite residues. Summing the geometric series yields the thermal denominator of \eqref{eq:6}. The ratio to the point spectrum is $a\sin(\omega\chi/a)/(\Upsilon\omega\sinh\chi)$. It is even in $\omega$, so emission and absorption acquire the same factor.

Independence and reflection symmetry give $\mathbb{E}[\Upsilon^{-1}]=\mathbb{E}[(1-a^2\xi_1^2)^{-1}]^2$, between $1$ and $(1-a^2\ell^2)^{-2}$. At $a=2\omega_0$ and $\omega_0\ell=10^{-3}$ the remaining product in \eqref{eq:5} lies between $1-(1+\omega_0^2/a^2)\chi^2/6$ and $1$, with $\chi\le 2a\ell/(1-a\ell)$. Thus $|g-1|<8.1\times10^{-6}$.

The acceleration derivative obeys $\omega_0|\partial_a g|<6.8\times10^{-6}$. Differentiate $\mathbb{E}[\Upsilon^{-1}]$ separately, using $\mathbb{E}[\xi_1^2]\le\ell^2/3$. Its derivative is bounded by $4a\ell^2/[3(1-a^2\ell^2)^3]$. For the remainder use $|\partial_a\Upsilon^{-1}|\le2\ell/(1-a\ell)^3$, $|\partial_a\chi|\le2\ell/(1-a\ell)^2$, and $|\partial_a(\omega_0\chi/a)|\le(\omega_0/a)[2\ell/(1-a\ell)^2+2\ell/(1-a\ell)]$. The slopes of $y/\sinh y$ and $\sin y/y$ have absolute value at most $y/3$ on this interval.

\textbf{Markov and secular errors.} The terms in \eqref{eq:4} are controlled by the memory of the field, measured by $I=2\int_0^\infty s|\operatorname{Re}\mathcal G^+_\ell(s)|\,ds$ with $\mathcal G^+_\ell$ the Wightman function averaged over the detector. Let $\ell_0=0.9\ell$ be the radius of the uniform ball before smoothing. Positivity and stationarity give $|\mathcal G^+_\ell(s)|\le\mathcal G^+_\ell(0)\le3/(4\pi^2\ell_0^2)$. The second inequality follows by filling a ball around either point at the maximum density $3/(4\pi\ell_0^3)$ in the equal-time correlation $1/(4\pi^2\ell_\xi^2)$. Beyond the lag $s_0=2.1\ell$ all pairs are timelike since $(1-a\ell)s_0>2\ell$. Their correlation has absolute value $1/[4\pi^2(\Upsilon\bar s^2-\ell_\xi^2)]$, with $\bar s=(2/a)\sinh(as/2)\ge s$. Subtract $1/(\Upsilon\bar s^2)$ from the inverse denominator and use $\bar s\ge s$ on the remainder. Integrating both terms, with $y_0=as_0/2$, gives
\begin{equation}
\begin{aligned}
&I \le \frac{3s_0^2}{4\pi^2\ell_0^2}+\frac{1}{2\pi^2(1-a\ell)^2}\Big[y_0\coth y_0\\
&-\ln(2\sinh y_0)-\tfrac12\ln\!\Big(1-\frac{4\ell^2}{(1-a\ell)^2s_0^2}\Big)\Big]<0.805 .
\end{aligned}\label{eq:correlation-bound}
\end{equation}

For $\mu=10^{-2}$, \eqref{eq:correlation-bound} bounds $\mu^2|\partial_\omega\mathcal G_{\mathrm{sym}}|$, $\mu^2|\partial_\omega\Delta|$ and $\mu^2|\Delta|/\omega_0$ by $8.05\times10^{-5}$. The rates give $\mu^2\mathcal G_{\mathrm{sym}}/\omega_0<8.68\times10^{-6}$.

To isolate the secular approximation, keep the coupling of the coherence to its complex conjugate. Its strength is $\Omega_1=[(\Gamma/2)^2+(\mu^2\Delta)^2]^{1/2}$, with $\Gamma$ including the factor $g$ and $\Omega=\omega_0+\mu^2\Delta$. The coherence $\rho_{eg}=\langle e|\rho|g\rangle$ then oscillates at $\nu=(\Omega^2-\Omega_1^2)^{1/2}$ \cite{r36}, which differs from $\Omega$ by $\Omega-\nu=\Omega_1^2/(\Omega+\nu)$. Since $|\rho_{eg}(0)|\le1/2$ and $\tau e^{-\Gamma\tau/2}\le2e^{-1}/\Gamma$, this offset contributes at most $e^{-1}(\Omega-\nu)/\Gamma$ to the absolute coherence difference. The remaining conjugate and sine terms contribute at most $(\Omega_1+\Omega-\nu)/(2\nu)$. The sum is below $1.11\times10^{-4}$ uniformly in time for the two Markov equations. A uniform finite-coupling error estimate relative to the microscopic detector remains open.

\textbf{Numerical values.} For a bump proportional to $\exp[-1/(1-(|\boldsymbol\xi|/(0.1\ell))^2)]$ on $|\boldsymbol\xi|<0.1\ell$, four scrambled Sobol averages with $2^{18}$ position pairs each give $g-1=4.89351(6)\times10^{-7}$ and $\omega_0\partial_a g=6.52468(5)\times10^{-7}$. Parentheses give standard errors across scrambles. We use a central difference with step $10^{-3}\omega_0$ and common samples. With $p=e^{-bg/\kappa}$ and $p_a=bp(g\kappa_a/\kappa^2-\partial_a g/\kappa)$ in \eqref{eq:acceleration-column}, the blind duration at $\theta=\pi/3$ shifts from $b=1.40205483$ to $1.40206121$.

\end{appendices}

\bibliography{references}

\end{document}